%% file: main.tex
\documentclass[sigconf,nonacm]{acmart}
\usepackage{needspace,xurl}
\makeatletter
\let\hyxmp@parse@acmart\relax
\makeatother
\hypersetup{keeppdfinfo,pdfcontactemail={hjiang@ysu.edu}}
\setcopyright{none}
\usepackage{amsmath,booktabs,tabularx,listings,tikz}

\usepackage{xcolor}
\definecolor{parared}{HTML}{A63A3A}

\newcommand{\mypara}[1]{%
  \noindent\textbf{\color{parared}#1}\hspace{0.5em}%
}

\usepackage{enumitem}
\setlist[itemize,1]{
  label={\textcolor{parared}{\rule[0.12ex]{0.75ex}{0.75ex}}},
  leftmargin=*,
  labelsep=0.5em,
  itemsep=0.25em,
  topsep=0.4em
}

\usetikzlibrary{arrows.meta,positioning,fit,backgrounds}
\definecolor{snlirblue}{HTML}{146B8C}
\definecolor{snlirorange}{HTML}{BF6D35}
\definecolor{snlirbrown}{HTML}{9B542F}
\definecolor{snlirteal}{HTML}{008C88}

\newcommand{\ReversibleCostSaving}{9.78}
\newcommand{\sys}{SNLIR}
\newcommand{\code}[1]{\texttt{#1}}

\newcommand{\HistGap}{4.03}
\newcommand{\ExploreGap}{2.49}
\newcommand{\SelectGap}{1.54}
\newcommand{\GatCBR}{6.28}
\newcommand{\GatGlobal}{3.78}
\newcommand{\EdgeCount}{41,088}

\title[SNLIR and GPU Schedule Search]{SNLIR: Can Repair Dependencies Guide Schedule Search in LLM-Assisted GPU Programming?}

\newcommand{\authorcontact}[2]{%
  \affiliation[obeypunctuation=true]{%
    \normalsize\institution{#1}\city{}\country{}\endgraf
    \href{mailto:#2}{\nolinkurl{#2}}}}
\author{Hailong Jiang}
\authornote{Corresponding author.}
\authorcontact{Youngstown State University}{hjiang@ysu.edu}
\author{Jianfeng Zhu}
\authorcontact{Pennsylvania State University}{jbz5714@psu.edu}
\author{Feng Yu}
\authorcontact{Youngstown State University}{fyu@ysu.edu}
\author{Siddharth Swain}
\authorcontact{I Machines, Inc.}{swain.chandan@gmail.com}
\renewcommand{\shortauthors}{Jiang, Zhu, Yu, and Swain}

\begin{document}
\raggedbottom

\begin{abstract}
Changing a GPU schedule can invalidate several kernels at once.
A generator that tracks those dependencies knows what it must
repair. Can it also use them to decide which schedule to try next?
We present SNLIR, a structured natural language intermediate
representation that separates a trial assignment from a lasting
commitment. Plugins reopen choices in response to evidence and
propagate changes to their users. In controlled repairs, changing
two of 32 modules saved 93\% of source emission. In graph attention,
however, SNLIR trailed a source generator with the same plugins
by \HistGap{} percentage points after ten proposals. We trace
\ExploreGap{} points to the schedules visited and \SelectGap{} to
selection among them. Across \EdgeCount{} directed revisions of
896 GPU schedules, the affected set added little predictive power
beyond the fields being edited. We test this distinction with a
controller that ranks expected improvement per unit of revision
work. It reached the best measured rendering schedule from all
64 starts, yet a permuted dependency map did too. On graph
attention, unrestricted expected improvement reduced the mean
gap from \GatCBR\% to \GatGlobal\% on 50 paired starts.
These results separate the dependencies needed to repair a
program from the evidence needed to spend a GPU evaluation.
\end{abstract}

\maketitle
\section{Introduction}
\label{sec:intro}
A faster GPU program pays off every time a model answers a
request or a renderer draws a frame. Finding that program can
require many attempts. Large language models (LLMs) can now
write kernels, act on compiler diagnostics and use profiles to
refine an implementation~\cite{kernelbench,cutegen}. The appeal
for application developers is especially strong when an
optimization spans several kernels. A generator can change the
way one kernel produces data together with the way the next
consumes it. This is also where a seemingly small edit can go
wrong.

Consider a pair of kernels in Qwen attention~\cite{qwencheckpoint}.
One packs queries in groups of 128. The other uses that grouping
to locate each query and compute its scores. At 1,024 keys the
scores occupy 512\,KiB per block, more than twice the shared
memory available on our H100. Reducing the group to 32 brings
the footprint down to 128\,KiB. We tried changing just the
reader. The kernel launched, but 28.9\% of the first-layer output
elements fell outside tolerance. The repair had to reach a
packing kernel that never stored an attention score.

A source editor can make both changes. Indeed, a developer who
knows the coupling can tie both uses to one parameter. The harder
question for a generator is what to preserve as a program evolves.
CuBridge recovers structure from expert kernels~\cite{cubridge},
and profile-guided generators use measurements to inform later
edits~\cite{cutegen}. Yet identical source and an identical
execution log can describe two different plans. In one, the
generator tried 128 to obtain a measurement. In the other, it
promised subsequent consumers a layout based on 128. The first
plan permits a new trial immediately. The second requires the
generator to reopen a decision and check its users. The distinction
matters whenever a trial precedes the evidence needed to choose.

Our central insight is that \emph{kernels must agree within a
trial even when the generator has yet to commit across trials}.
We build this distinction into \textbf{SNLIR}, a Structured Natural
Language Intermediate Representation. A block retains its
computation, interface and alternatives alongside any source it
has acquired. A concrete assignment suffices to run it. A separate
binding records what future steps must respect. Once evidence
calls a binding into question, a plugin follows the dependencies
back to the responsible choice. The controller then follows them
forward, regenerating affected modules and retaining independent
implementations. In Qwen this process links a resource limit to
the tile and the tile to both sides of the address calculation.

\mypara{Repair cost and search efficiency.}
Cross-kernel dependencies connect per-block resources, data
movement and whole-application latency. Evaluating each new
schedule occupies an accelerator. We ask both how much work can
be saved on a given revision and whether an optimizer uses fewer
evaluations to reach competitive performance. These questions
require different controls. A generator that edits less code can
still spend every proposal on the same slow schedule.

The Qwen repair suggests a simple search rule. When the
model repeats a schedule, use the opportunity to test an
alternative that touches as little of the program as possible.
We implemented this rule in a plugin. On graph attention, the generator
tried more distinct schedules than a source editor with the same
plugin, yet it found a competitive schedule on only three of ten
starts. The editor succeeded on eight. Why did a mechanism that
could repair a program precisely do so little to guide the search?

We answer that question by following the same decision through
three measurements. First, by timing every legal schedule twice,
we can tell whether a search missed a good program or discarded
one it had already found. All seven graph-attention failures
were misses. Second, we time the act of revising a program from a
fixed parent. An edit's reach predicts how much source can be kept,
but several quite different edits have the same reach. Finally,
we hold the predictor and candidates fixed and change the price
assigned to that reach. In global graph-attention search the
price increases the gap by 3.11 points. Remeasuring the chosen
programs gives 3.09 points. On the renderer the price helps,
yet changing which fields incur it preserves the entire gain.

\Needspace{4\baselineskip}
\mypara{Contributions.}
\begin{itemize}
\item We introduce a versioned representation and a repair protocol
that let a generator defer an open choice or reopen a commitment
and check the kernels that depend on it.
\item We separate discovery from selection in 896 measured GPU
schedules and connect each to the actions a generator actually
took. Directed edits from identical parent states expose when
the cost of a change is identifiable.
\item We implement Cost-Benefit-Aware Revision (CBR) and isolate
the effects of its candidate pool, performance model and dependency
charges through paired search, all-start enumeration and independent
GPU checks of the selected schedules.
\end{itemize}

\section{Background and Motivation}
\label{sec:problem}
The right time to choose depends on how the missing information
will become available. A consumer may supply it on the next call.
A timing measurement requires an executable program first. A resource
limit can sometimes settle the question before either kernel runs.

\subsection{When the next call supplies the constraint}
In our two-call task, the LLM first describes a producer that computes
$z=0.5x+0.125$ for each element of an $M\times N$ matrix. Suppose it
also writes $z$ in row-major order. The first element of the second
row then sits at offset $N$.

The second call reveals two alternative consumers. One expects $2z$
at offset $N$. The other expects $0.5z$ at offset 1, the column-major
position. Each decodes its input and applies column softmax. Neither
can read the producer's output directly. The generator can keep the
producer and insert a conversion on each branch, paying for it on
every invocation. It can also revise the stores once for each branch.

Here the arithmetic was settled on the first call. Only the layout
and encoding needed to wait. A generator that retains the arithmetic
can emit each branch's stores once the contracts arrive.

\subsection{When the answer requires a run}
In 3D Gaussian splatting (3DGS)~\cite{gaussians}, a renderer builds
a list of Gaussians for each image tile. Splitting a $16\times16$
tile into four $8\times8$ tiles changes the amount of work twice.
If a Gaussian's projected bounds lie in one quadrant, pixels in the
other three can skip it. If the bounds span all four, the renderer
must generate and sort four entries for that Gaussian.

Both tile sizes can produce the same pixels. To learn which saves
time overall, the generator needs a full frame from a concrete
schedule. Leaving the tile size open across calls lets it run one
size now and try the other later without changing the bounds or
partitioning strategy.

\subsection{When evidence reaches an earlier decision}
For Qwen, once the key count and storage plan are known, the
generator can calculate the score footprint in advance. At 1,024
keys, each query needs 4\,KiB for unpadded scores. Reducing the
thread count cannot shrink that array. Changing the number of
queries per tile can, but it also changes where the packing kernel
must write them. Moving the scores to global memory removes the
shared-memory restriction altogether.

Our repair task starts after the generator has committed to 128.
It must trace the limit back to a choice it can revise and then
trace the replacement forward to every use of that choice.
Deferring an initial decision and revising an existing one thus
place different demands on the representation.

\section{\sys{} Design}
\label{sec:design}
\begin{figure*}[t]
\centering
\input{figures/system_overview}
\caption{One iteration of \sys{}. (a) The controller checks a complete trial $\hat b_t$ against the persistent state. Plugins can inspect a partial program and return evidence (amber). (b) Block $p$ can run with a row-major layout before binding it. The sequence below the block shows a later commitment and revision. (c) A layout change reaches $p,c,o$ but leaves $u$ independent.}
\Description{The LLM and controller form a complete trial from the
persistent IR. The evaluator returns scoped measurements through plugins.
A block with two layouts can test row-major before binding. Changing the
binding later updates packing, reading, and assembly while retaining an
independent input.}

\label{fig:system}
\end{figure*}
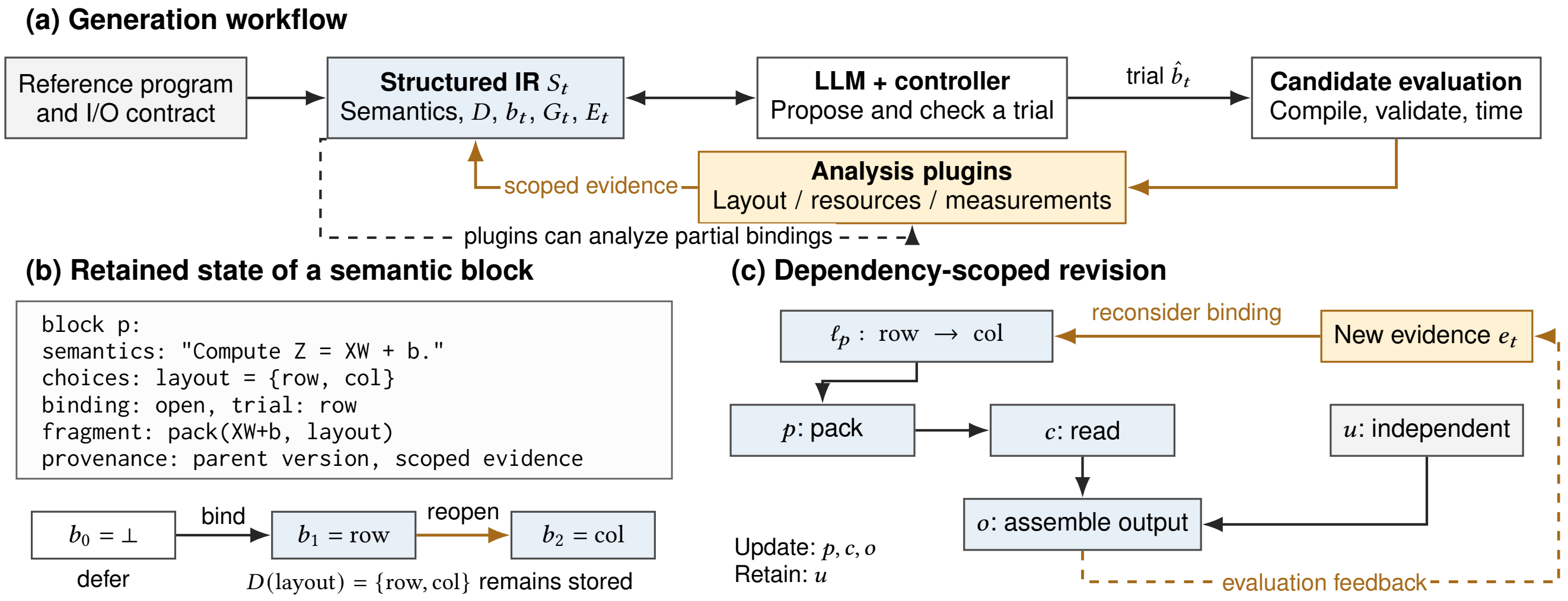

Figure~\ref{fig:system}(a) follows one iteration. The controller
passes the current blocks and the evidence available for them to
the LLM. The model can extend a partial program, request a trial,
or revise an earlier choice. Plugins can check a partial proposal
as soon as the relevant choices are known. To execute a trial, the
controller checks a complete assignment, materializes the affected
fragments, and sends the program to a GPU worker. The returned
diagnostics and measurements become evidence for the next call.

The controller keeps two records throughout this process. The
\emph{trial assignment} $\hat b_t$ says what actually ran. The
\emph{binding} $b_t$ says what the next proposal must respect.
A successful trial supplies evidence about $\hat b_t$. The next
call can still vary any field that the model left open.

\subsection{What persists across implementations}
\label{sec:hierarchy}
HAppA aggregates embeddings of fixed-size code segments to
predict application resilience~\cite{jiang2024happa}. For repair,
we group operations by interface so the controller can trace a
change to its users.
A block has a stable identifier, a natural-language description of
its computation, an interface, and an optional implementation
fragment. The description stays with the block after code generation.
For example, the Qwen tiling block reminds the LLM to account for a
partial final tile even when it changes the size of every full tile.
The conceptual block below combines the description from our
implementation with its interface, dependencies, and a later
observation recorded by the Qwen adapter.

\noindent\begin{minipage}{\columnwidth}
\begin{lstlisting}[basicstyle=\ttfamily\footnotesize,columns=fullflexible]
tiling (within prefill)
  "Partition query rows into tiles, including
   a ragged final tile."
  inputs     rotated queries, keys
  output     tile geometry
  query_tile {32, 64, 128}, bound to 128
  users      query packing, score storage
  evidence   at 1,024 keys, shared scores
             for 64 queries exceed 227 KiB
\end{lstlisting}
\end{minipage}

On the next call, the LLM can consult the description alongside
the failed proposal. The controller checks identifiers, domains,
and explicit constraints supplied by task adapters and plugins.
For instance, the adapter identifies the consumers of the geometry.
A numerical check at a ragged length tests whether the resulting
implementation handles the final tile. These checks give the description a concrete test without assuming
that the controller can infer a contract from English.

What information must persist to support that next call? At step
$t$ the controller maintains
\begin{equation}
 S_t=(P,\mathcal{B},D,C_t,b_t,G_t,E_t,A_t,\pi_t).
 \label{eq:state}
\end{equation}
Here $P$ is the reference computation and numerical contract, and
$\mathcal{B}$ is the collection of blocks. A \emph{choice} $c$ names
an implementation decision with domain $D(c)$. Its binding $b_t(c)$
is a committed value or $\bot$ if open. The constraints $C_t$ restrict
combinations of choices. The graph $G_t$ links choices to code and
producers to consumers. The controller records evidence and its scope
in $E_t$, artifact identities in $A_t$, and the parent version in $\pi_t$.

For the tiling block, committing to 128 changes $b_t$ while leaving
32 and 64 in $D$. A shared-memory constraint may rule out 64 for one
prompt and storage plan. Keeping the domain intact lets the generator
reconsider 64 when those conditions change.

\subsection{Executing a trial with open choices}
To decide whether a partial binding still admits a trial, the
controller considers its completions. Write $a\succeq b$ when the complete assignment $a$ agrees with
every bound choice in $b$. The feasible completions are
\begin{equation}
 \mathcal{F}_t(b)=\{a\in\prod_c D(c)\mid a\succeq b,\ C_t(a)=\mathrm{true}\}.
 \label{eq:feasible}
\end{equation}
A binding is feasible exactly when this set is nonempty. The
controller requires $\hat b_t\in\mathcal{F}_t(b_t)$. Projecting
this set onto an open choice gives its feasible values. The
composition evaluator enumerates at most 4,096 assignments.

Consider the projection block $p$ in Figure~\ref{fig:system}(b).
It computes $Z=XW+b$ and packs $Z$ in row-major or column-major
order. The layout plugin recognizes the pack and read operations.
It requires the reader to match the producer layout $\ell_p$ or
use \code{auto}, which follows the producer. Four of the six
producer--reader pairs satisfy this rule.

\begin{table}[t]
\centering\small
\caption{Identical stores, different next steps. The reader stays
open in both states. Each run uses the same \code{row} producer and
\code{auto} reader.}
\label{tab:binding}
\begin{tabular*}{\columnwidth}{@{\extracolsep{\fill}}lll@{}}
\toprule
Trial $\hat b_t$ & Binding $b_t(\ell_p)$ & Next trial with \code{col} \\
\midrule
\code{row + auto} & $\bot$ (open) & Use a compatible reader \\
\code{row + auto} & \code{row} & Reopen $\ell_p$ first \\
\bottomrule
\end{tabular*}
\end{table}

Table~\ref{tab:binding} gives the same executed program two possible
histories. With both choices open, all four pairs remain feasible
after the successful run. Committing just the producer to \code{row}
leaves two. An execution log can establish that the row-major
program passed. The persistent binding determines whether the
controller can accept \code{col} on the next call.

\subsection{Attaching evidence to the program that ran}
A plugin records where its evidence applies. A failure in a
composition can exclude an assignment for the source template
that produced it. A timing observation needs the executed
assignment, source, and workload. Even the model's most recent
request can identify the wrong program.

For example, suppose a 3DGS generator requests $16\times16$ tiles
for a third time after two valid runs with the same schedule and
open fields. The timing plugin can propose an untested $8\times8$
trial with the same bounds and partitioning. If the controller
runs it, it records both schedules. The new frame time belongs to
$8\times8$, and tile size remains open. Changing a previously
bound field also produces a reopening record.

The two image widths select mutually exclusive rendering paths,
so each has its own timing history. In a network, one layer's
output feeds the next. The plugin compares those schedules using
full-model latency. A change in several fields gives evidence about
the combination, without identifying the contribution of any one
field.

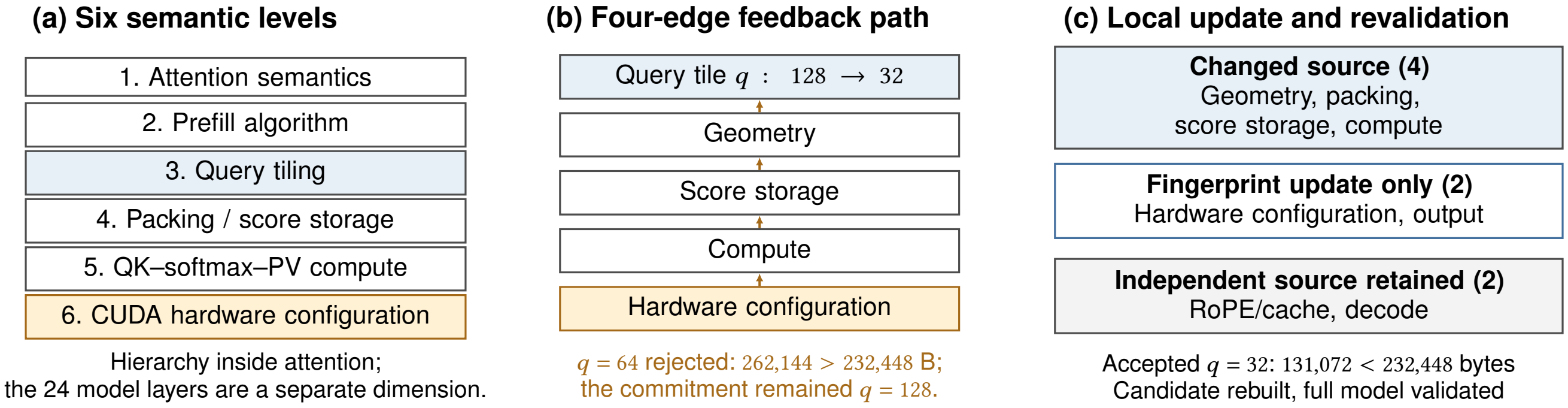
\begin{figure*}[t]
\centering
\input{figures/qwen_revision}
\caption{Qwen repair at $K=1024$. (a) The six levels describe attention within one layer. (b) Read upward from the launch limit to the query tile. Rejecting 64 preserves the parent at 128. (c) Read forward from the accepted size of 32. Six fingerprints change, four fragments need new source, and the worker rebuilds and checks the full model.}
\Description{Three panels distinguish the semantic hierarchy, the upward resource-dependency path, and changed versus retained source modules for tile 128 to 32 repair.}
\label{fig:revision}
\end{figure*}

\subsection{Tracing a limit back to a commitment}
A binding with $\mathcal{F}_t(b_t)=\varnothing$ admits no executable
trial under the current constraints. \emph{Reopening} releases a
binding so the model can reconsider it. A \emph{revision} installs
a checked change in a child version. A \emph{restart} constructs
a new plan and may reuse available code. A \emph{repair} succeeds when the resulting program passes
the required checks after a failure.

Figure~\ref{fig:revision} follows one actual Qwen repair. The
resource plugin first matches the device observation to the
program version and artifact fingerprints. It works backward from
the launch request through the compute plan, score storage, and
tile geometry to the query tile $q$. Unpadded scores for $q$ queries
and $K$ keys require $4qK$ bytes. With $K=1024$, the device allows 227\,KiB per block.
Of the supported sizes $\{32,64,128\}$, only $q=32$ fits. In the earlier pilot, both generators had the raw measurements, public code,
and domains. The plugin also supplied \sys{} with feasible sizes
for each layout and padding combination.

The model proposed 64. The controller rejected its 256\,KiB request
locally, so the parent still bound $q$ to 128. The next proposal
of 32 required 128\,KiB and passed. The version history therefore
contains one accepted change, $128\rightarrow32$, and the evidence
from the unsuccessful attempt remains available.

\subsection{Propagating a change and checking the result}
Once the model changes $q$, the controller follows dependencies
forward. For straight-line compositions it extracts choice
references and producer--consumer edges from the abstract syntax
tree. The Qwen adapter instead declares the artifacts read by each
module. Which fragments and prior checks might a change affect?
For revised choices and fragments $R$, the smallest set containing
$R$ and all downstream dependents is
\begin{equation}
 I(R)=\operatorname{lfp}_X\bigl(R\cup\{v\mid (u,v)\in G_t,\ u\in X\}\bigr).
 \label{eq:closure}
\end{equation}
Starting at $R$, the controller adds dependents until the set stops
growing. In Figure~\ref{fig:system}(c), changing $\ell_p$ reaches the packer
$p$, reader $c$, and output $o$. The independent input $u$ feeds
the same output, but no path from $\ell_p$ reaches $u$.

The controller recomputes fingerprints in topological order using
each fragment's source, choices, and parent fingerprints. With
$q=32$, geometry, packing, score storage, and computation all need
new source. Launch and output retain their source but acquire new
fingerprints. The launch line illustrates why. Both versions call
\code{lib.configure(kernel, 256)}. The thread count stays at 256,
while the kernel argument now carries a smaller memory request.
RoPE/cache and decode keep both their source and fingerprints.

All six affected modules thus require reconsideration even though
only four source fragments change. The Qwen worker rebuilds the
candidate and validates the full model. A separate cache for
library compositions allows both methods to load matching public
binaries. Every executed candidate receives fresh numerical checks.

\subsection{Choosing which decision to revisit}
\label{sec:cbr}
A capacity violation points to a particular buffer. A slow run
can implicate almost any choice. For instance, changing the
tile size in a flat renderer changes the counts, prefix scan,
sort keys and ranges used to construct the work lists. Under a
coarse partition part of this work is shared. The same edit can
therefore reach different artifacts, even before it runs.

We use this asymmetry to test a policy we call
\emph{Cost-Benefit-Aware Revision} (CBR). Each module declares
the artifacts a field invalidates. For a move from $x$ to $y$,
we take the union of the affected artifacts in the target
context, counting a shared artifact once per module. Let $K$ be
the size of this union and $A$ the number of distinct declared
artifacts across modules. We charge
\begin{equation}
 W_\lambda(x,y)=1+\lambda K/A . \label{eq:charge}
\end{equation}
The first unit covers one attempt, including any generation,
building, validation and execution. At $\lambda=1$ a full refresh
costs one extra unit. This explicit work model lets us vary the
price of a revision without giving the controller future timings.
All programs still require validation. When seconds are the
objective and no transition times are available, the controller
falls back to unit charges for ranking.

\mypara{Estimating a benefit.}
Given the valid observations $h$ in this search, a Gaussian
process (GP) models log latency in milliseconds. We center and
scale the observations by their mean and standard deviation,
flooring the latter at 0.01. The covariance is
$\exp(-d_H(x,y)/2)$ for Hamming distance $d_H$, with observation
noise variance 0.01 in standardized units. One observation thus
gives a constant prior mean for the remaining schedules. Let
$m,s$ be the predictive mean and standard deviation after
undoing standardization in log space. With incumbent latency
$T_i$, set $b=(1-\delta)T_i$ and $z=(\log b-m)/s$. For the
standard normal CDF $\Phi$, expected improvement in ms is
\begin{equation}
 G(y\mid h)=b\Phi(z)-\exp(m+s^2/2)\Phi(z-s).
 \label{eq:ei}
\end{equation}
At zero variance we use $\max(0,b-\exp m)$. Uncertainty enters
through this expectation. We fix $\delta=0.007663$ from the
median absolute relative discrepancy of repeated measurements
of the same graph-attention schedules during development.

\mypara{Taking a step.}
CBR enumerates untried legal one- and two-field edits from
the incumbent. At a recorded duplicate it instead branches
from the requested tuple, still comparing to the incumbent.
It discards unaffordable moves and maximizes $G/W_\lambda$,
breaking ties by canonical tuple ID. A proposal may reopen
bound fields. The parent survives a rejected candidate and
the attempt consumes its slot. After a valid observation the
earliest fastest trial becomes the incumbent. An empty pool
ends the search. For $n$ observations, $p$ candidates and $d$
fields, dense inference costs
$O(n^3+pn^2+pnd)$ after caching static action descriptors.
The pool, ranking, trigger and selection rule can be exchanged
independently. This lets us test the dependency charge against
a policy that sees exactly the same alternatives.

\section{Implementation and Study Design}
\label{sec:method}
The controller and adapters are written in Python. The model
reads the natural language computation. The controller checks
typed fields and predicates. An isolated worker builds programs,
checks their outputs and records synchronized timings on an
NVIDIA H100 NVL. We ask three questions.

\begin{itemize}
\item \textbf{RQ1.} Why did selective revision fall behind a
matched source editor on graph attention?
\item \textbf{RQ2.} What does coupling predict about the cost
and potential gain of a revision?
\item \textbf{RQ3.} When does CBR find faster programs than
equally informed search policies?
\end{itemize}

We reuse a completed LLM study to diagnose RQ1. Its model was
GPT-5.4 nano (2026-03-17) with low reasoning effort and at most
8,192 completion tokens. A service seed pairs calls without
ensuring identical samples. For RQ2 we reconstruct transitions
on the host and use separate controlled experiments to measure
full repair costs. For RQ3 we run the controller from scratch
without model calls and return locked choices to the GPU.
We report paired percentile intervals from 10,000 bootstrap
resamples of whole starts or input seeds within application.
Intervals are marginal and conditional on shared timing tables.

\subsection{Searching over application schedules}
\label{sec:app-protocol}
In a three-layer graph attention network (GAT)~\cite{gat} on
ogbn-arxiv~\cite{ogb}, the hidden layers share a schedule and
the output layer has its own. Row partitioning, fusion, padding,
and thread mapping give $24^2=576$ combinations. In a dynamic
graph CNN (DGCNN)~\cite{dgcnn} on ModelNet40~\cite{modelnet}, four
layers independently choose neighbor ordering and edge construction
($4^4=256$). In 3DGS, each width (960 or 1,920 pixels) has eight
combinations of bounds, partitioning, and tile size ($8^2=64$).
Each width uses one schedule across Bonsai, Counter, Flowers, and
Treehill from Mip-NeRF~360~\cite{mip360}.
On an H100 NVL we time one graph, a batch of 16 point clouds, or
one frame in FP32, including schedule-dependent input preparation
and output assembly. We take the median of 36 synchronized wall
times in six randomly interleaved blocks. For 3DGS we take the
geometric mean of the eight scene--width medians. We check network
outputs against the reference, including all 2,468 ModelNet40 test
examples, and require exact pixel agreement for 3DGS.

The candidate sets come from parsing the emitted dispatch
functions back to their typed tuples. We keep every legal tuple,
including those with nearly identical performance. Both the
search pass and the independent scoring pass execute all 896
tuples on the same inputs in separately randomized shards
(four, three and one respectively). All pass both times. A native
reference accompanies each shard. Identical schedules receive a
common score. A fresh allocation checks the locked choices, both
passes' leaders and candidates within 1\% of the scoring minimum.

\mypara{A blind search with a known denominator.}
For each of ten paired seeds (620301--620310), each method
starts at the same uniformly drawn tuple. It has nine further
proposals. A legal request pays for one lookup in the search
table, even if a duplicate returns the same observation. A
rejected request consumes its slot. At each prefix the controller
locks the valid tuple with lowest search latency, resolving ties
by arrival order. For budget $B$, the independent table scores
that choice $c_B$ against its own minimum over the space $\Omega$,
\begin{equation}
 g_B=100\left(\frac{T_{\rm score}(c_B)}
 {\min_{c\in\Omega}T_{\rm score}(c)}-1\right).
 \label{eq:gap}
\end{equation}
We report mean percentage gap and the fraction with $g_B\leq5$.
A missing selection counts as a failure with undefined gap.
The original contrasts at ten lookups, subject to the ten-proposal
cap, subtract Matched and Local from \sys{} within seed.
Five model replies were lost during a storage outage. We charged
those slots without retry. No scoring value entered a prompt or
a selection. Replay measures observation efficiency. We also
run ten live GPU rounds for two new renderer seeds.

\mypara{Controls for information and action.}
Direct edits complete scheduling functions, sees its own results
and can retain any valid program. Dedup replaces a repeated tuple
by an untried one at minimum Hamming distance, then lowest
canonical index. Matched retains the source interface and adds
the same domains, semantics, dependency metadata, block
comparisons and automatic actions as \sys{}, using an external
record. Only \sys{} carries the open and bound fields in this pair.
A requested change to a bound field records a reopening in the
same call. It does not require a separate proposal.

In the three-proposal pilot a third identical request could trigger a
probe. In the ten-proposal study any repeated tuple is eligible. A
previously measured regression of at least 3\% with agreement
in four of six blocks can restore the faster tuple. Otherwise
the controller orders untested neighbors by affected artifact
count, field, module and domain order. It can change one field
per width in 3DGS. Exhausted neighborhoods fall back to Dedup.
Every action occupies the current slot. We record the requested
tuple, action, executed tuple and incumbent separately.

Random samples without replacement. Local accepts improvements,
tries a joint two-field move after two stalls and restarts after
three. The GP baseline fits a Gaussian process
to standardized log latency with an exponential Hamming kernel
and minimizes the posterior mean minus 1.5 standard deviations.
None sees the independent scores.

\subsection{From histories to controlled interventions}
We reconstructed 5,200 prefixes, including overlapping prefixes
of longer runs. For a trajectory starting at gap $S$, let $H_B$
be the lowest independent gap among programs visited by $B$.
The discovery gain is $D_B=S-H_B$ and selection loss is
$L_B=g_B-H_B$. For each paired start, subtracting Matched gives
\begin{equation}
 \Delta g_B = \Delta S-\Delta D_B+\Delta L_B .
 \label{eq:account}
\end{equation}
Only the analyst sees $H_B$. At an actual probe we can replace
the next action, accept it using search observations and score
the resulting incumbent independently. We average these effects
within start. We stop at that step because a changed history
would require new model responses.

\mypara{Transition measurements.}
Each of 896 parents is a committed version with one valid
observation. We applied every distinct one- and two-field edit
in five randomized host passes from identical snapshots. The
first encounter is separate from the median of the other four.
The timer covers parsing, updating state, emitting source and
checking its identity. Shared builds in the timing tables
cannot supply a build cost for an individual transition. The
gain label is $100(1-T_{\rm score}(y)/T_{\rm score}(x))$.
A gain above $100\delta$ counts as an improvement and one below
$-100\delta$ as a degradation. A legal single edit never forces
a companion edit in these products.

\mypara{Controller-only comparison.}
We knew all three earlier summaries and used GAT for development.
We fixed the diagnostic splits first and the policies before
the new runs. We draw 50 starts per task (seeds 622001--622050)
by the original rule. Every policy pays for the same first
observation and at most nine further proposals. A metered
interface exposes only queried observations. The score table
is separate. We also rerun the ten historical starts and check
exact sequence agreement for GP, Local and Random.

The three primary comparators are Unit (identical pool and
model, $\lambda=0$), the original global GP and a global GP
maximizing $G/W_1$ (GP-cost). Global EI maximizes $G$ over
that same unrestricted pool. We run a local GP, singles only,
cheapest first, a field-count proxy, confidence bounds, two
alternate charges and a margin-based selector. To exercise the
original plugin and Dedup without model responses, a scripted
proposer repeats the incumbent every round. We label this
control Repeat. The Bound variant divides the log improvement
bound $\log T_i-m+1.5s$ by $W_1$. Margin requires a relative
improvement above $\delta$ for every incumbent change. It differs from the historical LLM experiment.

We score the final incumbent at ten proposals and count hits
at each prefix. An early stop retains the last incumbent.
Time to first hit is capped at ten for misses. A separate run
limits every method to ten work units using Eq.~\eqref{eq:charge}
at $\lambda=1$, including policies that ignore price when ranking.
Timings of policy decisions and host updates are recorded separately.

\subsection{Fixing the change and varying its reach}
\label{sec:couple}
Let $N$ count generated modules, $F$ the direct users of a
changed choice, and $K_{\mathrm{aff}}$ the number of modules
whose contracts require rechecking. The affected fraction is
$\rho=K_{\mathrm{aff}}/N$. We separately count fragments whose
text changes. In Qwen, $N=8$, $F=1$ and $K_{\mathrm{aff}}=6$,
including the two modules that only change identity.

To vary these quantities independently we use executable GPU
graphs. Each module averages its inputs, rotates the columns
by one, applies an affine map and writes a physical matrix.
Every module supplies an observable output. A layout change
requires a designated subset to store transposed matrices.
The required output layouts define the oracle independently
of the controller's graph. A separate implementation checks
all logical outputs by concatenating slices, on both $32\times64$
and $33\times67$ inputs. We also restore stale code at the first,
middle and last affected positions, deduplicating coincident
indices. In development, an elementwise map commuted with
transpose and let a stale reader/writer pass. The column shift
makes the chosen axis observable.

Each of 13 cells uses ten input seeds and two independent
allocations. We average the two measurements within seed before
resampling. We vary $N$ from 4 to 64 at $K_{\mathrm{aff}}=2$,
then vary $K_{\mathrm{aff}}$ from 0 to 32 at $N=32$. At $(32,8)$
we also replace the chain by a shared binding, a fan-out or a
fan-out followed by a join. These graphs perform different
amounts of arithmetic. Each comparison pairs methods on the
same graph and inputs.

\mypara{What the timer includes.}
In a warm worker, the timer starts with the new layout and ends
when both numerical checks have synchronized. Each method starts
from the correct parent. We randomize their order. \emph{Selective}
uses a per-module emitter with the original version and fingerprint
checks. \emph{All} invokes that emitter for every module.
\emph{Patch} edits the affected source literals using the public
layout contracts. \emph{Template} supplies a shared argument.
All four compile the complete Python program against installed
GPU operators. We also time a template with cached bytecode.
No arm reuses validation. There is no LLM call in this comparison.

\subsection{From a fixed action to a model repair}
\label{sec:app-method}
We run the pretrained Qwen2.5-\allowbreak 0.5B-\allowbreak Instruct
model~\cite{qwencheckpoint} in BF16 on an H100 NVL. It has 24 layers
and 494,032,768 parameters. At each layer the generated region applies
rotary position embeddings (RoPE) to projected queries and keys,
updates and reads the live key--value (KV) cache, and computes
causal grouped-query attention. The pinned official model supplies
the projections and the rest of the network.

We first change the resident tile from 128 to 32. The earlier
controller called the full builder before retaining unchanged
source. Our new emitter skips unaffected fragments. We compare
100 paired host assemblies and check that both paths and a
literal patch yield identical source. We validate the shared
result twice in separate full-model jobs.

We then let the model choose from the same resource-filtered
menu through a binding or a source interface. Both see dependencies
and feasible alternatives. One menu contains two 32-query
resident layouts. The other adds global scores and native
scaled dot-product attention (SDPA). In one condition the limit
is known from the start. In the other the model sees the failed
128-query parent. The latter replays measured hardware evidence.
The constraint is statically computable once the shape and device
are known. Each of the four conditions uses six paired seeds and
one call per method. We validate every distinct output separately
and map each selection to its source hash.

At batch size four and $S=1,024$, we check executable candidates
at $S$ and $S+1$ to exercise the tail tile. To accommodate differences
between BF16 backends~\cite{sdpanumerics}, we set absolute and relative
tolerances of $(0.02,0.02)$ for region outputs, $(0.01,0.01)$ for
the KV prefix, and $(0.5,0.02)$ for logits. Per-sequence logit RMS
error must be at most $0.16$. We allow a teacher-forced top-token
mismatch or the first divergence in free generation only when the
top two reference logits differ by at most $0.1$.
BMOA~\cite{jiang2026bmoa} shows why disagreement with a baseline
alone cannot establish a loss of accuracy.

After warmup we alternate candidate and native execution for five
repetitions. The median wall time covers a 32-token request
(prefill and 31 decode steps) and excludes loading, compilation,
and validation.

\section{Evaluation}
\label{sec:eval}
\subsection{RQ1. Why did selective revision fall behind on GAT?}
\label{sec:conditions}
After ten proposals the original \sys{} workflow was within
5\% of the independent minimum on 22 of 30 starts. Direct
succeeded on 12, Dedup on 23, Matched on 27 and GP on 25
(Table~\ref{tab:search}). GAT accounts for all five fewer hits
than Matched. We can follow those failures through the schedules
the generator saw and the ones it kept.

\begin{table*}[t]
\centering\small
\caption{Historical workflow replay at a cap of ten proposals and ten charged
lookups. Each application has ten paired starts. Lower absolute
latency and gap are better. Hits count selected programs within
5\% of the independent minimum. Unique counts sum distinct tuples
within runs over all 30 starts. GP is an exploratory Gaussian
process baseline. The native row gives median shard anchors
outside the schedule space.}
\label{tab:search}
\begin{tabular*}{\textwidth}{@{\extracolsep{\fill}}lrrrrrrrrrr@{}}
\toprule
&\multicolumn{3}{c}{GAT (graph)}&\multicolumn{3}{c}{DGCNN (batch)}&\multicolumn{3}{c}{3DGS (frame)}&\\
\cmidrule(lr){2-4}\cmidrule(lr){5-7}\cmidrule(lr){8-10}
Method & ms & Gap (\%) & Hits & ms & Gap (\%) & Hits & ms & Gap (\%) & Hits & Unique\\
\midrule
Direct & 26.793 & 9.14 & 2 & 10.723 & 2.24 & 8 & 1.466 & 9.49 & 2 & 92 \\
Dedup & 25.955 & 5.73 & 6 & 10.746 & 2.46 & 8 & 1.346 & 0.52 & 9 & 299 \\
Matched & 25.625 & 4.38 & 8 & 10.690 & 1.91 & 10 & 1.355 & 1.16 & 9 & 271 \\
\textbf{SNLIR} & 26.615 & 8.41 & 3 & 10.645 & 1.49 & 10 & 1.346 & 0.52 & 9 & 278 \\
Local & 26.180 & 6.64 & 4 & 10.924 & 4.15 & 6 & 1.394 & 4.09 & 4 & 300 \\
Random & 25.882 & 5.43 & 5 & 10.655 & 1.59 & 10 & 1.451 & 8.32 & 2 & 300 \\
GP & 25.668 & 4.56 & 5 & 10.608 & 1.14 & 10 & 1.339 & 0.00 & 10 & 300 \\
Measured min. & 24.549 & --- & --- & 10.489 & --- & --- & 1.339 & --- & --- & --- \\
Native & 45.684 & --- & --- & 12.270 & --- & --- & 2.671 & --- & --- & --- \\
\bottomrule
\end{tabular*}
\end{table*}

\mypara{A miss and a mistaken choice have different remedies.}
Both GAT workflows started 14.76\% above the minimum on average.
\sys{} closed 9.45 points by discovery and gave back 3.10
through selection. Matched closed 11.94 and gave back 1.56.
Table~\ref{tab:decomp} accounts for the paired difference.
A fresh measurement of 41 locked and near-leading schedules
reduced the gap difference to 2.18 points $[0.58,4.01]$ relative
to the remeasured scoring leader. The original leader itself
lost first place.

\begin{table}[t]
\caption{Where the GAT gap arose. Ten historical LLM pairs,
independent score at ten proposals. Entries are contributions
to gap in points under Eq.~\eqref{eq:account}. Lower is better.}
\label{tab:decomp}
\centering\small
\begin{tabular*}{\columnwidth}{@{\extracolsep{\fill}}lrrr@{}}
\toprule
Term & \sys{} & Matched & Difference [95\% CI]\\
\midrule
Start & $14.76$ & $14.76$ & $0.00\ [0.00,0.00]$ \\
Discovery & $-9.45$ & $-11.94$ & $2.49\ [0.80,4.32]$ \\
Selection & $3.10$ & $1.56$ & $1.54\ [0.09,2.93]$ \\
\midrule
Final gap & $8.41$ & $4.38$ & $4.03\ [1.33,6.62]$ \\
\bottomrule
\end{tabular*}
\end{table}

We first hold every executed tuple fixed. In an exploratory
rescore we retain the incumbent unless the next measured
improvement exceeds $\delta$. This changes five \sys{}
selections and one Matched selection. The mean \sys{} gap
falls by 2.47 points $[0.97,4.11]$. Applying the rule to both
leaves a difference of 1.85 points $[-0.08,3.93]$. Yet the hit
counts stay at three and eight. On every failed \sys{} start,
even an oracle choosing among the visited programs would miss.
Thus a better selector can change the mean substantially
without closing the coverage deficit.

\mypara{Which schedules were missed?}
Summing distinct tuples within runs gives 94 for \sys{}
and 91 for Matched. Cutting each pair to its smaller
distinct count still leaves 3.67 points $[0.88,6.40]$.
Of 51 qualifying schedules, 47 lie in a set of 64 that split
both dispatches into nonzero chunks and use 32 threads with
no padding in the hidden layers. Matched visited this region
on eight starts and \sys{} on four. We found the region after
scoring and excluded it from the policy. Hard commitments did
not block entry. All 900 possible single edits at 90 recorded
parents materialized correctly, including 723 requiring a
reopening. The executed path reopened a binding 69 times.

\mypara{What the plugin actually changed.}
Among 90 post-start proposals, \sys{} repeated a tuple 40
times. Six triggered restorations and 34 triggered probes.
Matched had nine restorations and 43 probes. Both intervened
on every start. Immediately before either workflow first probed,
the mean difference was already 2.13 points $[-1.31,6.55]$
at pair-specific cutoffs. Six final \sys{} selections first
appeared in probes. Of the 34 probes, 25 changed padding,
eight changed hidden threads and one changed hidden chunking.

Dropping the impact key but keeping lexical order changes
33 of 34 decisions. The mean next-step improvement over the
recorded choice is only 0.33 points $[-1.31,2.25]$. Sampling
uniformly among the minimum-impact ties yields 0.57
$[0.18,1.02]$. Sampling all untried singles yields 0.54
$[-0.43,1.48]$ on \sys{} histories and $-0.77$
$[-1.69,-0.05]$ on Matched histories. CBR changes 29 of 34
and 33 of 43 actions, respectively, with improvements of
0.753 $[-0.004,1.682]$ and 0.487 $[-0.016,0.975]$.
These are one-step interventions. The evidence implicates
tie order and the state in which the rule fires, but cannot
assign the entire discovery loss to the plugin.

\mypara{Could a joint edit unlock the missed region?}
We enumerated legal four-corner comparisons. When neither
single change clears the noise margin, a joint change can
still clear it. This happens in 9 of 1,152 directed hidden
chunk--thread comparisons and 19 of 576 fusion--padding
comparisons. In the output layer the counts are 41 and 54
with the same denominators. Joint moves offer an escape in
some states. Whether to spend a query on one remains open.

\mypara{Other workloads.}
On DGCNN both workflows reached the target on all ten starts.
The mean difference of $-0.42$ points became $+0.14$
$[-0.08,0.38]$ when 34 candidates were remeasured. For 3DGS,
disabling automatic exploration reduced \sys{} from nine hits
to two. Dedup and Always Open also reached nine. Disallowing
reopening rejected 75 of 100 proposals. A separate allocation
of 17 renderer candidates preserved the leader. These outcomes
depend strongly on which actions a controller permits.

\subsection{RQ2. What does decision coupling predict?}
\mypara{Work avoided by a fixed repair.}

All five methods passed both numerical checks in all 260 cases
per method (13 cells, ten inputs and two allocations). All 580
stale-module mutations were detected. For every fixed change,
selective lowering, all-module lowering and the matched patch
produced byte-identical final code. The work needed to obtain
that code differed sharply.

\mypara{Size and reach.}
At $N=32$ and $K_{\mathrm{aff}}=2$, selective lowering emitted
98 bytes in two modules. All-module lowering emitted 1,410 bytes,
including 30 unaffected modules. Only three literal bytes differed
between the final and parent sources. Avoiding the extra emission
saved 18.5\,$\mu$s in the update stage (95\% interval
14.4--23.3). Both methods still traversed the graph, computed
fingerprints, compiled a complete program and verified it on the
GPU. Mean time to a verified program was 2.141 versus 2.314\,ms.
The paired difference of $-172\,\mu$s had a wide interval
$[-497,2]$, with differences of $-13$ and $-332\,\mu$s on
the two allocations.

At 64 modules with the same local edit, the end-to-end saving
was 54\,$\mu$s $[39,71]$. It was positive on both allocations.
When all 32 modules changed, the emitters produced identical
volumes and the time difference fell to $-4\,\mu$s $[-16,7]$.
There is no monotone break-even point in these data.

\mypara{The cost of knowing what to keep.}
At $(32,2)$ the selective path spent 380\,$\mu$s updating state,
372\,$\mu$s building the program and 1,390\,$\mu$s validating it.
Patch and Template took 1.716 and 1.711\,ms in total. Patch was
425\,$\mu$s faster $[408,445]$. Reusing template bytecode brought
the total to 1.307\,ms. A developer who already has a parameter
for the entire change can avoid the cost of reconstructing and
verifying a versioned decision graph.

The same distinction holds at fixed reach. At $(32,8)$ the
chain has one direct user and depth eight. Eight direct users
of a shared choice have depth one. Fan-out and join have one
direct user and depths two and three. All avoid emitting 24
modules. Mean update savings over All were 18, 13, 15 and
36\,$\mu$s respectively. The corresponding end-to-end savings
were 114, 23, 1 and 38\,$\mu$s. Only the join's interval excluded
zero in this exploratory slice. Counting reachable modules
predicts avoided emissions more reliably than it predicts time.

\mypara{Revising Qwen.}
A 128-to-32 revision changes the four sources shown in
Figure~\ref{fig:revision}. Launch and output must be checked again,
so selective lowering visits six modules. The earlier implementation
had instantiated all eight before restoring two. Median host
assembly took 240\,$\mu$s with selective emission, 237 with All,
238 in the earlier implementation and 90 for a direct patch.
Both complete validations of the shared resident program passed.
The public CUDA extension took 39.7 and 37.3 seconds to build
in the two jobs. Candidate Python compilation took approximately
0.25\,ms. Neither job reused the first validation.

\begin{table}[t]
\centering\small
\caption{Shared Qwen menu. Each method makes 24 choices across
the two release times and menus. The last two rows are available
in only 12 choices per method. Latency is measured per unique
program. Native medians in the same jobs span 310--317\,ms.}
\label{tab:menu}
\begin{tabular*}{\columnwidth}{@{\extracolsep{\fill}}lrrr@{}}
\toprule
Implementation & SNLIR & Matched & Request (ms)\\
\midrule
Resident, D-major & 10 & 11 & 680.7 \\
Resident, Q-major & 10 & 8 & 713.6 \\
Global scores & 0 & 3 & 350.4 \\
SDPA & 4 & 2 & 321.6 \\
\bottomrule
\end{tabular*}
\end{table}

All four implementations passed the full-model checks. Thus
both interfaces mapped 24/24 decisions to verified programs.
This ceiling arises from the common feasible menu. It leaves
little room for the representation to improve repair success.
The resident programs used no global score matrix yet took
more than twice as long as SDPA (Table~\ref{tab:menu}).
In the extended menu \sys{} chose SDPA in 4/12 calls and Matched
in 2/12. With the failed parent present the two methods each
retained its layout and switched to a 32-query resident tile
in four of six extended-menu choices. This test measures selection among public implementations.

\mypara{Separating initial binding from repair.}
In an earlier pilot only \sys{} received a derived feasible
menu. Over three calls it succeeded on six of six pairs, versus
five for ordinary editing. Among jointly successful pairs the
geometric mean ordinary-to-\sys{} latency ratio was $0.987\times$.
Giving both interfaces the menu removes the observed feasibility
advantage. A separate keep-or-restart comparison found ten
successes per arm, with \ReversibleCostSaving\% lower API cost
when reopening was enabled. Both arms rebuilt every candidate.

\mypara{Can we predict which application edit will pay off?}
The controlled graphs vary reach independently. The application
adapters expose a shallower dependency relation from fields
to artifacts. For GAT and DGCNN, once we know which one or two
fields changed, we know $K$ exactly in all 36 field sets per
task. In 3DGS, $K$ varies within 11 of 21 sets because tile
invalidation depends on the destination partition. These counts
describe declared users. They cannot identify a physical
multi-kernel critical path.

We measured 30,528 GAT, 9,216 DGCNN and 1,344 renderer
transitions on an Apple M4. First-encounter medians were
12.13, 54.33 and 26.71\,$\mu$s. Warm medians were 11.54,
53.06 and 26.23\,$\mu$s. For single edits, Spearman correlations
of $K$ with warm time were 0.067, 0.089 and 0.012.
GAT edits with $K=4$ gave 2.98\% mean positive gain beyond the
margin, versus 1.43\% at $K=3$. On DGCNN the mean fell from
1.51\% at $K=4$ to 0.18\% at $K=5$. Different fields populate
these groups. Even for GAT alone only 9.3\% of moves from
parents within 5\% of the minimum improved beyond the margin,
compared with 47.8\% elsewhere.

\begin{table}[t]
\centering\small
\caption{Held-out directed edits. Each cell compares basic
features with the same predictor plus dependency features.
Errors are mean absolute errors. Top one measures how often
the predicted best edit is best among held-out neighbors.}
\label{tab:prediction}
\begin{tabular*}{\columnwidth}{@{\extracolsep{\fill}}lrrr@{}}
\toprule
Task & Host ($\mu$s) & Gain (points) & Top one (\%) \\
\midrule
GAT & 0.202 / 0.202 & 4.430 / 4.430 & 18.9 / 18.9 \\
DGCNN & 0.599 / 0.599 & 0.840 / 0.840 & 58.2 / 58.2 \\
3DGS & 0.448 / 0.456 & 5.803 / 5.909 & 48.4 / 46.9 \\
\bottomrule
\end{tabular*}
\end{table}

To control for edit identity, we fit standardized ridge
regressions with unit penalty. The base inputs are the field
set, parent values, transitions, edit and domain sizes, module
count, number of alternatives and observed parent log latency.
The augmented inputs add $K$, $K/A$, check count, maximum
per-module reach and reach per changed field. We split vertices
in half, discard crossing edges and reverse the train and test
halves. No endpoint appears on both sides of a fold.

Table~\ref{tab:prediction} shows why a cost-based ordering is
difficult to justify from the correlations. On 3DGS, where we
can distinguish reach from identity, adding graph features
slightly increases both errors. The Brier score for predicting
degradation changes from 0.1092 to 0.1099. Holding out an
entire application is harder. The graph model's gain errors
are 114.23, 5.92 and 155.25 points, compared with 113.24,
6.39 and 158.78 for the base model. These linear models
extrapolate poorly across scales and previously unseen field
identities. Both pick the best move under 3\% of the time on
each held-out task. We therefore keep $K$ out of the benefit
predictor and test its influence through the explicit charge.

\subsection{RQ3. When does pricing a revision help search?}
\label{sec:rqthree}
We now let the controller choose every move after the
common start. Table~\ref{tab:controller} reports its locked
choices and Figure~\ref{fig:budget} follows the same trajectories.
The 50 seed draws yield 49, 46 and 32 distinct starts. Giving
each distinct start one vote changes the CBR-minus-Unit estimates
to $-0.60$, $-0.02$ and $-0.65$ points. The main results use all
paired draws. All queried tuples are valid and distinct within
each run. Two DGCNN single-edit runs exhaust their neighborhoods
after nine queries. We retain both in the denominator.

\begin{table*}[t]
\caption{Controller-only replay. Mean independent gap (\%) and final hits out of 50 at ten paid proposals.
Differences in points subtract each comparator from CBR with paired 95\% intervals. Negative favors CBR.
The first three contrasts are primary. Remaining controls vary the pool, ranking, selector or proposer.}
\label{tab:controller}
\centering\small
\begin{tabular*}{\textwidth}{@{\extracolsep{\fill}}lrrcrrcrrc@{}}
\toprule
&\multicolumn{3}{c}{GAT}&\multicolumn{3}{c}{DGCNN}&\multicolumn{3}{c}{3DGS}\\
\cmidrule(lr){2-4}\cmidrule(lr){5-7}\cmidrule(lr){8-10}
Method & Gap & Hits & CBR minus row & Gap & Hits & CBR minus row & Gap & Hits & CBR minus row\\
\midrule
\textbf{CBR} & 6.28 & 27 & --- & 1.45 & 49 & --- & 0.00 & 50 & --- \\
Unit & 6.83 & 24 & $-0.55\ [-1.82,0.67]$ & 1.47 & 47 & $-0.01\ [-0.55,0.54]$ & 0.42 & 46 & $-0.42\ [-0.83,-0.10]$ \\
GP & 4.44 & 35 & $1.84\ [0.50,3.24]$ & 1.08 & 50 & $0.37\ [-0.06,0.83]$ & 1.15 & 39 & $-1.15\ [-1.77,-0.63]$ \\
GP-cost & 6.89 & 21 & $-0.62\ [-2.01,0.79]$ & 1.82 & 47 & $-0.37\ [-0.99,0.25]$ & 0.00 & 50 & $0.00\ [0.00,0.00]$ \\
\midrule
Global EI & 3.78 & 43 & $2.50\ [1.18,3.94]$ & 1.26 & 50 & $0.19\ [-0.24,0.65]$ & 1.15 & 39 & $-1.15\ [-1.77,-0.63]$ \\
Local GP & 6.30 & 24 & $-0.03\ [-1.11,1.06]$ & 1.47 & 47 & $-0.02\ [-0.55,0.54]$ & 0.42 & 46 & $-0.42\ [-0.83,-0.10]$ \\
Singles & 4.89 & 31 & $1.39\ [0.47,2.34]$ & 0.74 & 50 & $0.71\ [0.28,1.19]$ & 0.00 & 50 & $0.00\ [0.00,0.00]$ \\
Cheapest & 11.11 & 28 & $-4.84\ [-7.29,-2.61]$ & 1.27 & 50 & $0.18\ [-0.31,0.70]$ & 5.04 & 27 & $-5.04\ [-6.78,-3.36]$ \\
Field count & 6.51 & 24 & $-0.23\ [-1.49,1.01]$ & 1.52 & 47 & $-0.07\ [-0.59,0.48]$ & 0.52 & 45 & $-0.52\ [-0.94,-0.10]$ \\
Bound & 6.09 & 25 & $0.19\ [-0.25,0.76]$ & 1.46 & 47 & $0.00\ [-0.30,0.30]$ & 0.00 & 50 & $0.00\ [0.00,0.00]$ \\
$\lambda=0.1$ & 6.28 & 26 & $0.00\ [-0.86,0.83]$ & 1.45 & 46 & $0.00\ [-0.27,0.29]$ & 0.00 & 50 & $0.00\ [0.00,0.00]$ \\
$\lambda=10$ & 6.48 & 26 & $-0.21\ [-0.86,0.45]$ & 0.80 & 50 & $0.65\ [0.19,1.14]$ & 0.00 & 50 & $0.00\ [0.00,0.00]$ \\
Margin & 5.86 & 28 & $0.42\ [-0.14,1.03]$ & 1.94 & 44 & $-0.48\ [-0.87,-0.09]$ & 0.00 & 50 & $0.00\ [0.00,0.00]$ \\
\midrule
Repeat & 8.50 & 30 & $-2.22\ [-4.46,-0.22]$ & 1.22 & 50 & $0.23\ [-0.22,0.72]$ & 3.55 & 24 & $-3.55\ [-4.67,-2.52]$ \\
Repeat + Dedup & 14.77 & 19 & $-8.50\ [-12.58,-4.88]$ & 4.49 & 23 & $-3.04\ [-3.88,-2.21]$ & 8.27 & 15 & $-8.27\ [-9.81,-6.68]$ \\
Local & 5.26 & 31 & $1.02\ [-1.11,2.91]$ & 2.88 & 41 & $-1.43\ [-2.37,-0.54]$ & 8.09 & 13 & $-8.09\ [-9.98,-6.21]$ \\
Random & 5.19 & 30 & $1.09\ [-0.27,2.53]$ & 2.30 & 43 & $-0.84\ [-1.54,-0.16]$ & 10.61 & 8 & $-10.61\ [-12.38,-8.82]$ \\
\bottomrule
\end{tabular*}
\end{table*}
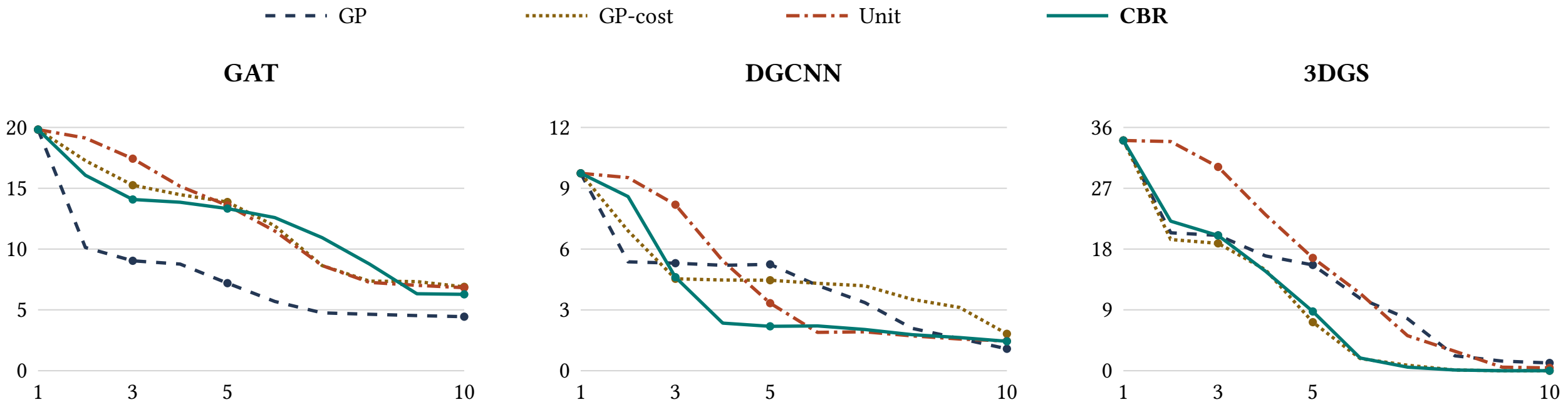
\begin{figure*}[t]
\centering
\begin{tikzpicture}[x=1cm,y=1cm,font=\footnotesize]
\definecolor{ink}{HTML}{243754}
\definecolor{redline}{HTML}{B04424}
\definecolor{teal}{HTML}{007973}
\definecolor{goldline}{HTML}{89620F}
\draw[ink,dashed,line width=1pt] (3.00,3.75)--(3.65,3.75) node[right,black]{GP};
\draw[goldline,densely dotted,line width=1pt] (5.75,3.75)--(6.40,3.75) node[right,black]{GP-cost};
\draw[redline,dash pattern=on 4pt off 1.5pt on 1pt off 1.5pt,line width=1pt] (8.50,3.75)--(9.15,3.75) node[right,black]{Unit};
\draw[teal,line width=1pt] (11.25,3.75)--(11.90,3.75) node[right,black]{\textbf{CBR}};
\begin{scope}[shift={(0.60,0)}]
\node[font=\small\bfseries] at (2.25,3.15){GAT};
\draw[black!16] (0,0.000) -- (4.5,0.000);\node[left] at (0,0.000){0};
\draw[black!16] (0,0.643) -- (4.5,0.643);\node[left] at (0,0.643){5};
\draw[black!16] (0,1.285) -- (4.5,1.285);\node[left] at (0,1.285){10};
\draw[black!16] (0,1.927) -- (4.5,1.927);\node[left] at (0,1.927){15};
\draw[black!16] (0,2.570) -- (4.5,2.570);\node[left] at (0,2.570){20};
\node[below] at (0.00,-.03){1};
\node[below] at (1.00,-.03){3};
\node[below] at (2.00,-.03){5};
\node[below] at (4.50,-.03){10};
\draw[ink,dashed,line width=1.0pt,line join=round] (0.00,2.5470) -- (0.50,1.3016) -- (1.00,1.1611) -- (1.50,1.1265) -- (2.00,0.9249) -- (2.50,0.7315) -- (3.00,0.6110) -- (3.50,0.5963) -- (4.00,0.5823) -- (4.50,0.5707);
\fill[ink] (0.00,2.5470) circle (1.25pt);
\fill[ink] (1.00,1.1611) circle (1.25pt);
\fill[ink] (2.00,0.9249) circle (1.25pt);
\fill[ink] (4.50,0.5707) circle (1.25pt);
\draw[goldline,densely dotted,line width=1.0pt,line join=round] (0.00,2.5470) -- (0.50,2.2193) -- (1.00,1.9597) -- (1.50,1.8597) -- (2.00,1.7821) -- (2.50,1.5303) -- (3.00,1.1104) -- (3.50,0.9462) -- (4.00,0.9414) -- (4.50,0.8859);
\fill[goldline] (0.00,2.5470) circle (1.25pt);
\fill[goldline] (1.00,1.9597) circle (1.25pt);
\fill[goldline] (2.00,1.7821) circle (1.25pt);
\fill[goldline] (4.50,0.8859) circle (1.25pt);
\draw[redline,dash pattern=on 4pt off 1.5pt on 1pt off 1.5pt,line width=1.0pt,line join=round] (0.00,2.5470) -- (0.50,2.4580) -- (1.00,2.2398) -- (1.50,1.9478) -- (2.00,1.7462) -- (2.50,1.4758) -- (3.00,1.1107) -- (3.50,0.9329) -- (4.00,0.9018) -- (4.50,0.8771);
\fill[redline] (0.00,2.5470) circle (1.25pt);
\fill[redline] (1.00,2.2398) circle (1.25pt);
\fill[redline] (2.00,1.7462) circle (1.25pt);
\fill[redline] (4.50,0.8771) circle (1.25pt);
\draw[teal,line width=1.0pt,line join=round] (0.00,2.5470) -- (0.50,2.0646) -- (1.00,1.8088) -- (1.50,1.7797) -- (2.00,1.7127) -- (2.50,1.6174) -- (3.00,1.4056) -- (3.50,1.1266) -- (4.00,0.8130) -- (4.50,0.8067);
\fill[teal] (0.00,2.5470) circle (1.25pt);
\fill[teal] (1.00,1.8088) circle (1.25pt);
\fill[teal] (2.00,1.7127) circle (1.25pt);
\fill[teal] (4.50,0.8067) circle (1.25pt);
\end{scope}
\begin{scope}[shift={(6.33,0)}]
\node[font=\small\bfseries] at (2.25,3.15){DGCNN};
\draw[black!16] (0,0.000) -- (4.5,0.000);\node[left] at (0,0.000){0};
\draw[black!16] (0,0.642) -- (4.5,0.642);\node[left] at (0,0.642){3};
\draw[black!16] (0,1.285) -- (4.5,1.285);\node[left] at (0,1.285){6};
\draw[black!16] (0,1.927) -- (4.5,1.927);\node[left] at (0,1.927){9};
\draw[black!16] (0,2.570) -- (4.5,2.570);\node[left] at (0,2.570){12};
\node[below] at (0.00,-.03){1};
\node[below] at (1.00,-.03){3};
\node[below] at (2.00,-.03){5};
\node[below] at (4.50,-.03){10};
\draw[ink,dashed,line width=1.0pt,line join=round] (0.00,2.0854) -- (0.50,1.1501) -- (1.00,1.1359) -- (1.50,1.1136) -- (2.00,1.1234) -- (2.50,0.9010) -- (3.00,0.7195) -- (3.50,0.4473) -- (4.00,0.3397) -- (4.50,0.2316);
\fill[ink] (0.00,2.0854) circle (1.25pt);
\fill[ink] (1.00,1.1359) circle (1.25pt);
\fill[ink] (2.00,1.1234) circle (1.25pt);
\fill[ink] (4.50,0.2316) circle (1.25pt);
\draw[goldline,densely dotted,line width=1.0pt,line join=round] (0.00,2.0854) -- (0.50,1.4774) -- (1.00,0.9710) -- (1.50,0.9582) -- (2.00,0.9557) -- (2.50,0.9232) -- (3.00,0.8966) -- (3.50,0.7537) -- (4.00,0.6683) -- (4.50,0.3897);
\fill[goldline] (0.00,2.0854) circle (1.25pt);
\fill[goldline] (1.00,0.9710) circle (1.25pt);
\fill[goldline] (2.00,0.9557) circle (1.25pt);
\fill[goldline] (4.50,0.3897) circle (1.25pt);
\draw[redline,dash pattern=on 4pt off 1.5pt on 1pt off 1.5pt,line width=1.0pt,line join=round] (0.00,2.0854) -- (0.50,2.0399) -- (1.00,1.7536) -- (1.50,1.1611) -- (2.00,0.7135) -- (2.50,0.4050) -- (3.00,0.4109) -- (3.50,0.3676) -- (4.00,0.3347) -- (4.50,0.3138);
\fill[redline] (0.00,2.0854) circle (1.25pt);
\fill[redline] (1.00,1.7536) circle (1.25pt);
\fill[redline] (2.00,0.7135) circle (1.25pt);
\fill[redline] (4.50,0.3138) circle (1.25pt);
\draw[teal,line width=1.0pt,line join=round] (0.00,2.0854) -- (0.50,1.8396) -- (1.00,0.9879) -- (1.50,0.5027) -- (2.00,0.4690) -- (2.50,0.4731) -- (3.00,0.4354) -- (3.50,0.3805) -- (4.00,0.3504) -- (4.50,0.3108);
\fill[teal] (0.00,2.0854) circle (1.25pt);
\fill[teal] (1.00,0.9879) circle (1.25pt);
\fill[teal] (2.00,0.4690) circle (1.25pt);
\fill[teal] (4.50,0.3108) circle (1.25pt);
\end{scope}
\begin{scope}[shift={(12.06,0)}]
\node[font=\small\bfseries] at (2.25,3.15){3DGS};
\draw[black!16] (0,0.000) -- (4.5,0.000);\node[left] at (0,0.000){0};
\draw[black!16] (0,0.643) -- (4.5,0.643);\node[left] at (0,0.643){9};
\draw[black!16] (0,1.285) -- (4.5,1.285);\node[left] at (0,1.285){18};
\draw[black!16] (0,1.927) -- (4.5,1.927);\node[left] at (0,1.927){27};
\draw[black!16] (0,2.570) -- (4.5,2.570);\node[left] at (0,2.570){36};
\node[below] at (0.00,-.03){1};
\node[below] at (1.00,-.03){3};
\node[below] at (2.00,-.03){5};
\node[below] at (4.50,-.03){10};
\draw[ink,dashed,line width=1.0pt,line join=round] (0.00,2.4320) -- (0.50,1.4567) -- (1.00,1.4300) -- (1.50,1.2129) -- (2.00,1.1172) -- (2.50,0.7644) -- (3.00,0.5496) -- (3.50,0.1576) -- (4.00,0.1014) -- (4.50,0.0819);
\fill[ink] (0.00,2.4320) circle (1.25pt);
\fill[ink] (1.00,1.4300) circle (1.25pt);
\fill[ink] (2.00,1.1172) circle (1.25pt);
\fill[ink] (4.50,0.0819) circle (1.25pt);
\draw[goldline,densely dotted,line width=1.0pt,line join=round] (0.00,2.4320) -- (0.50,1.3857) -- (1.00,1.3454) -- (1.50,1.0670) -- (2.00,0.5128) -- (2.50,0.1285) -- (3.00,0.0578) -- (3.50,0.0074) -- (4.00,0.0000) -- (4.50,0.0000);
\fill[goldline] (0.00,2.4320) circle (1.25pt);
\fill[goldline] (1.00,1.3454) circle (1.25pt);
\fill[goldline] (2.00,0.5128) circle (1.25pt);
\fill[goldline] (4.50,0.0000) circle (1.25pt);
\draw[redline,dash pattern=on 4pt off 1.5pt on 1pt off 1.5pt,line width=1.0pt,line join=round] (0.00,2.4320) -- (0.50,2.4208) -- (1.00,2.1528) -- (1.50,1.6487) -- (2.00,1.1916) -- (2.50,0.8166) -- (3.00,0.3700) -- (3.50,0.2053) -- (4.00,0.0372) -- (4.50,0.0298);
\fill[redline] (0.00,2.4320) circle (1.25pt);
\fill[redline] (1.00,2.1528) circle (1.25pt);
\fill[redline] (2.00,1.1916) circle (1.25pt);
\fill[redline] (4.50,0.0298) circle (1.25pt);
\draw[teal,line width=1.0pt,line join=round] (0.00,2.4320) -- (0.50,1.5797) -- (1.00,1.4284) -- (1.50,1.0514) -- (2.00,0.6258) -- (2.50,0.1344) -- (3.00,0.0377) -- (3.50,0.0074) -- (4.00,0.0000) -- (4.50,0.0000);
\fill[teal] (0.00,2.4320) circle (1.25pt);
\fill[teal] (1.00,1.4284) circle (1.25pt);
\fill[teal] (2.00,0.6258) circle (1.25pt);
\fill[teal] (4.50,0.0000) circle (1.25pt);
\end{scope}
\end{tikzpicture}
\caption{Controller-only replay. Mean independent gap in percent (vertical) after each paid proposal
(horizontal) on the same 50 paired starts. Vertical scales differ. Lower is better. The selected schedule can
change after a hit because selection uses a separate timing pass.}
\Description{CBR trails GP at ten proposals on GAT. It closes the DGCNN gap early. On 3DGS both charged
methods finish at zero gap while Unit and GP miss on some starts.}
\label{fig:budget}
\end{figure*}
\mypara{The price depends on the pool.}
Consider GAT with the same GP, improvement criterion and starting
information. With one- and two-field edits, pricing the affected
artifacts reduces the gap by 0.55 points, with an interval
spanning zero. With the full pool it \emph{increases} the gap
by 3.11 points $[1.85,4.40]$. The paired difference between
these effects is $-3.66$ points $[-5.43,-1.97]$. Without a
charge, opening the pool alone reduces the gap by 3.04 points
$[1.99,4.16]$. The global policy can test distant combinations
immediately. Pricing every invalidation changes the ranking
of those moves. This exploratory interaction explains
why a comparison against only GP-cost would miss the strongest
alternative.

\mypara{Joint moves have an opportunity cost.}
Restricting CBR to single edits reduces mean gap by 1.39 points
$[0.47,2.34]$ on GAT and 0.71 $[0.28,1.19]$ on DGCNN.
For DGCNN the single-edit policy reaches the threshold on
all 50 starts. The improvement survives an exploratory census
of all 256 possible starts, where singles average 0.77\% and
CBR averages 1.40\%. GAT has a different optimum among these
policies. Across its 576 starts global EI averages 3.89\%
and hits 470 times. CBR averages 6.10\% and hits 312 times.
The same controlled comparisons expose both useful long jumps
and the cost of adding distractions to a small neighborhood.

\mypara{A gain that survives the wrong map.}
The renderer has only one qualifying schedule. CBR reaches
it from 50 of 50 starts, versus 46 for Unit and 39 for GP.
GP-cost and singles also reach it on every start. We therefore
ran every possible start, then altered the dependency charge
without changing the actual program or its validation. CBR
succeeds on 64/64, Unit on 57/64 and GP on 52/64. Removing
conditional tile propagation from the charge still gives 64/64.
So does cyclically assigning each field the next field's
dependencies within a module. Reversing the price gives 62/64.
Across ten randomized tie orders, CBR achieves 62--64 hits and
Unit 54--62. A preference among candidates helps on this small
space. The exact dependency map is unnecessary for that result.

\mypara{Search time and program time.}
CBR first reaches the threshold after a capped mean of 6.94,
4.02 and 6.22 queries, versus 6.06, 5.46 and 8.00 for GP.
On GAT 29 CBR trajectories reach it at some point, but two lose
it before the end. Mean selection losses are 1.62, 0.38 and
0 points. Among 450 post-start trials per task, 213, 175 and
291 degrade beyond the noise margin relative to the incumbent.
An exploratory trial need not become the next incumbent.

At ten work units CBR averages 8.77\%, 1.78\% and 0.10\% gap.
Unit averages 7.26\%, 1.72\% and 2.88\%. The GAT ordering changes
with the budget metric. The initial action-cache scans took
1.465, 0.289 and 0.017 seconds. Median CBR decisions then took
86, 81 and 72\,$\mu$s and materialization took 30, 74 and
44\,$\mu$s. Even the 5th--95th percentile span of isolated host
update times is under 0.15\% of one fastest measured application
execution in each task. Actual marginal build and validation
times remain unknown. A time-based deployment would fall back
to Unit in all three tasks.

\begin{table*}[t]
\caption{Independent GPU measurements of locked selections. Entries are CBR minus comparator, divided by the
remeasured original leader, in percentage points [95\% paired interval]. A negative difference favors CBR.
The follow-up reuses the two original renderer measurements. It includes the first ten starts.}
\label{tab:confirm}
\centering\small
\begin{tabular*}{\textwidth}{@{\extracolsep{\fill}}llrrrr@{}}
\toprule
Cohort & Task & Tested IDs & Unit & GP & GP-cost\\
\midrule
Planned (10) & GAT & 30 & $0.56\ [-2.12,2.79]$ & $1.48\ [-1.75,4.75]$ & $-1.41\ [-4.93,1.96]$ \\
 & DGCNN & 17 & $0.45\ [-1.04,1.93]$ & $0.97\ [0.003,2.28]$ & $-0.37\ [-1.88,1.16]$ \\
 & 3DGS & 2 & $0.00\ [0.00,0.00]$ & $-1.09\ [-2.73,0.00]$ & $0.00\ [0.00,0.00]$ \\
\midrule
Follow-up (50) & GAT & 72 & $-0.89\ [-1.77,-0.03]$ & $1.12\ [0.06,2.19]$ & $-1.09\ [-1.97,-0.21]$ \\
 & DGCNN & 33 & $0.29\ [-0.16,0.78]$ & $0.53\ [0.14,1.01]$ & $-0.38\ [-1.00,0.25]$ \\
 & 3DGS & 2 & $-0.44\ [-0.87,-0.11]$ & $-1.20\ [-1.85,-0.65]$ & $0.00\ [0.00,0.00]$ \\
\bottomrule
\end{tabular*}
\end{table*}
\mypara{Do the selected programs stay fast?}
Before remeasurement we locked the finalists of the four
primary methods for the first ten new starts and the original
scoring leader. Each task used a fresh randomized allocation
with the original synchronization and numerical gates. All 49
tested schedules passed. In Table~\ref{tab:confirm} each signed
difference uses the remeasured leader as a common denominator.
The reference can itself be overtaken on a fresh allocation.

Because the GAT reference shifted, we separately remeasured
all six policies' locked choices on the 50 starts, including
global EI and singles. All 72 GAT and 33 DGCNN candidates
passed. The same two previously checked renderer programs cover
every selection. This follow-up includes the initial ten starts.
It reproduces the GAT penalty for pricing the full pool
(3.09 points $[2.18,4.00]$), while CBR remains 1.12 points
behind GP. DGCNN also favors GP. The renderer contrast rests on
only two timed programs. Resampling starts cannot measure
variation across independent devices.

As a sensitivity check, we widen the nine primary replay
intervals using Bonferroni tails of $0.025/9$ and 100,000
paired resamples. Only CBR versus GP on 3DGS excludes zero
($[-2.08,-0.42]$ points). The CBR versus Unit interval there
reaches zero. The all-start results describe the fixed tables
exactly, without treating repeated visits as independent.

\mypara{What transfers to a generator?}
On the original ten GAT starts controller-only CBR averages
4.79\%, 3.62 points below historical \sys{} $[-7.92,0.94]$
and 0.41 above Matched $[-1.92,3.10]$. These comparisons change
who proposes moves. Only the one-step interventions in RQ1
hold the model history fixed. An earlier online renderer test
ran 80 evaluations across four LLM workflows and two starts.
Its 551 GPU seconds and 842 elapsed seconds cover shared rounds.
They cannot establish an optimization-time saving for CBR.

\mypara{Earlier controls.}
An earlier three-proposal experiment let each method supply
its first schedule. The geometric mean speedup of \sys{} over
Direct was $1.056\times$ at 21.2\% higher API cost. Pooling
times for identical schedules reduced this to $1.049\times$.
On a separate heat-diffusion adapter, six of 16 scripted
repeated requests restored a faster version. All restored
programs were executed and checked. These tests concern the
original workflow and restoration mechanism.

\section{Related Work}
\label{sec:related}
\mypara{LLM-assisted optimization.}
KernelBench measures the correctness and speed of generated
kernels~\cite{kernelbench}. SeGaBench tests whether LLMs can
infer the conditions for a valid C/C++ optimization from
context~\cite{jiang2026segabench}. In \sys{}, a known constraint
can force coordinated edits across several kernels.
CuBridge lifts expert attention kernels
into an executable representation and uses reference-guided
lowering to reconstruct target implementations~\cite{cubridge}.
CuTeGen uses profiles to guide optimization~\cite{cutegen}.
Reasoning Compiler uses an LLM to propose transformations for a Monte
Carlo tree search~\cite{reasoningcompiler}. Its search tree
allocates samples among transformations. We study a complementary
question about the state each proposal inherits and control for
which actions a plugin takes on the model's behalf. We compare
these systems by functionality only.

\mypara{Schedules and alternatives.}
Ansor, TensorIR and Exo separate computation from implementation
choices~\cite{ansor,tensorir,exo}. Program sketches and e-graphs
retain unresolved or equivalent alternatives~\cite{sketch,egg}.
The MLIR Transform dialect provides tuning knobs, alternative
regions and mechanisms for recovering from failed transformations
\cite{transform}. In \sys{} the running value and the persistent
commitment can differ in the same version. A measured trial can
leave a choice open, and later evidence can reopen a commitment
while preserving a record of the former trial.

\mypara{Cost-aware optimization.}
Snoek et al.~\cite{snoekcost} use predicted evaluation duration to
allocate trials. CArBO reduces the influence of a learned cost
model as search proceeds~\cite{carbo}. We borrow the improvement
criterion. Our intervention prices the union of artifacts
invalidated between a specific parent and child. The unit-price
and unrestricted controls let us vary this signal separately
from the proposal domain, including when only work can be measured.

\mypara{Dependency-directed repair.}
Dynamic backtracking preserves unrelated assignments
\cite{backtracking}. Incremental build systems invalidate
artifacts using dependencies~\cite{buildsystems}. We connect
a failed GPU launch or a timing observation to the named decision
that also determines which producers and consumers to revisit.
The cost of maintaining those links is visible against a source
patch. Explicit checks matter because structural understanding
by an LLM need not imply correct execution semantics~\cite{llm4ir}.
Our tests establish numerical agreement on measured inputs.
Verified passes under formal input contracts address a different
guarantee~\cite{kcert}.

\section{Discussion and Limitations}
\mypara{When to use the graph.}
A generator changing the Qwen reader must revisit the packer
even if the change looks expensive. Otherwise it can return a
wrong answer. Among legal GAT schedules, the same obligation
count can describe two changes with very different consequences.
A useful interface therefore returns two separate objects to
a search policy, the artifacts it must refresh and the evidence
it can use to predict the value of a trial. The former determines
the scope of a repair. Its role in ranking needs a separate test.

\mypara{Scope of inference.}
We measure one accelerator type and finite domains provided by
task adapters. The minimum is specific to these inputs and timing
passes. A census removes uncertainty about initial schedules on
a fixed table, while repeated timings can still reverse an
ordering. GAT informed development and the other two workloads
were known. Independent measurements of locked programs cannot
remove design bias or test generalization to new workloads.
One promising test would vary reach within the same field and
time complete transitions from identical parents, including
compilation and validation. Our adapters expose little such
variation. Costs of writing adapters and training models are
outside these measurements.

\section{Conclusion}
A GPU generator needs enough information to revise a decision
without breaking its consumers. \sys{} makes this possible by
keeping trial values, commitments and dependencies distinct.
The GAT diagnosis shows why repair alone does not settle how
to spend the next evaluation. A more conservative selector
recovered much of the mean loss and none of the missed targets.
Across the three applications, the effect of charging for a
revision depended on the available moves. On GAT the charge
hurt global search. On the renderer it helped even with a
permuted map. For these workloads the strongest justification
for tracking dependencies is the ability to propagate and
check a change. Choosing the next change requires independent
evidence about its likely benefit.

\mypara{Use of generative AI.}
OpenAI Codex assisted with experimental design, implementation,
analysis, figure generation and manuscript drafting. The models
evaluated as experimental subjects are specified separately in
Section~\ref{sec:method}.

\clearpage
\balance
\bibliographystyle{ACM-Reference-Format}
\bibliography{references}
\end{document}

%% file: figures/system_overview.tex
\begingroup
\definecolor{fBlue}{HTML}{426F9E}
\definecolor{fBlueBg}{HTML}{E7EFF7}
\definecolor{fGold}{HTML}{A56A19}
\definecolor{fGoldBg}{HTML}{FFF1D3}
\definecolor{fGray}{HTML}{F3F3F3}
\begin{tikzpicture}[x=1cm,y=1cm,>=Latex,
 font=\fontfamily{phv}\fontsize{8}{9.2}\selectfont,
 box/.style={draw=black!70,fill=white,line width=.6pt,inner sep=4pt,align=center},
 arr/.style={->,line width=.8pt,draw=black!85},
 evidence/.style={->,line width=.9pt,draw=fGold},
 small/.style={font=\fontfamily{phv}\fontsize{7.4}{8.5}\selectfont,align=center},
 panel/.style={font=\fontfamily{phv}\fontsize{9}{10}\selectfont\bfseries,anchor=west},
 code/.style={font=\ttfamily\fontsize{8}{9.4}\selectfont,anchor=west},
 artifact/.style={box,minimum width=2.05cm,minimum height=.57cm}]

\node[panel] at (.02,6.48) {(a) Generation workflow};
\node[box,fill=fGray,minimum width=2.36cm,minimum height=.90cm] (task) at (1.25,5.63)
 {Reference program\\and I/O contract};
\node[box,fill=fBlueBg,minimum width=3.05cm,minimum height=.90cm] (ir) at (5.15,5.63)
 {\textbf{Structured IR $S_t$}\\Semantics, $D$, $b_t$, $G_t$, $E_t$};
\node[box,minimum width=3.35cm,minimum height=.90cm] (policy) at (10.02,5.63)
 {\textbf{LLM + controller}\\Propose and check a trial};
\node[box,minimum width=3.22cm,minimum height=.90cm] (worker) at (15.42,5.63)
 {\textbf{Candidate evaluation}\\Compile, validate, time};
\draw[arr] (task.east)--(ir.west);
\draw[arr,<->] (ir.east)--(policy.west);
\draw[arr] (policy.east)--node[small,above]{trial $\hat b_t$}(worker.west);
\node[box,fill=fGoldBg,draw=fGold,text width=4.55cm,inner sep=3pt,minimum height=.75cm] (plugin) at (10.02,4.63)
 {\textbf{Analysis plugins}\\Layout / resources / measurements};
\draw[evidence] (worker.south)--(15.42,4.63)--(plugin.east);
\draw[evidence] (plugin.west)--(5.15,4.63)--(ir.south);
\node[small,text=fGold,fill=white,inner sep=1pt] at (6.44,4.63) {scoped evidence};
\draw[arr,dashed] (ir.south west)-|(3.42,4.07)--(10.02,4.07)--(plugin.south);
\node[small,fill=white,inner sep=1pt] at (7.08,4.07) {plugins can analyze partial bindings};

\node[panel] at (.02,3.68) {(b) Retained state of a semantic block};
\draw[black!60,line width=.55pt,fill=black!1] (.03,1.38) rectangle (7.34,3.36);
\node[code] at (.20,3.09) {block p:};
\node[code] at (.20,2.79) {  semantics: "Compute Z = XW + b."};
\node[code] at (.20,2.49) {  choices: layout = \{row, col\}};
\node[code] at (.20,2.19) {  binding: open, trial: row};
\node[code] at (.20,1.89) {  fragment: pack(XW+b, layout)};
\node[code] at (.20,1.59) {  provenance: parent version, scoped evidence};
\node[box,minimum width=1.60cm,minimum height=.48cm] (unbound) at (1.00,.75) {$b_0=\bot$};
\node[box,fill=fBlueBg,minimum width=1.60cm,minimum height=.48cm] (bound) at (3.68,.75) {$b_1=\mathrm{row}$};
\node[box,fill=fBlueBg,minimum width=1.60cm,minimum height=.48cm] (rebound) at (6.35,.75) {$b_2=\mathrm{col}$};
\draw[arr] (unbound.east)--node[small,above]{bind}(bound.west);
\draw[evidence] (bound.east)--node[small,above]{reopen}(rebound.west);
\node[small] at (1.00,.27) {defer};
\node[small] at (4.75,.21) {$D(\mathrm{layout})=\{\mathrm{row},\mathrm{col}\}$ remains stored};

\node[panel] at (7.89,3.68) {(c) Dependency-scoped revision};
\node[box,fill=fBlueBg,minimum width=3.03cm,minimum height=.57cm] (choice) at (10.07,2.97)
 {$\ell_p:\ \mathrm{row}\ \rightarrow\ \mathrm{col}$};
\node[box,fill=fGoldBg,draw=fGold,minimum width=2.22cm,minimum height=.57cm] (obs) at (15.76,2.97)
 {New evidence $e_t$};
\draw[evidence] (obs.west)--node[small,above,text=fGold]{reconsider binding}(choice.east);
\node[artifact,fill=fBlueBg] (pack) at (9.02,1.92) {$p$: pack};
\node[artifact,fill=fBlueBg] (read) at (11.92,1.92) {$c$: read};
\node[artifact,fill=fGray] (other) at (15.76,1.92) {$u$: independent};
\draw[arr] (choice.south)--(10.07,2.47)--(9.02,2.47)--(pack.north);
\draw[arr] (pack.east)--(read.west);
\node[artifact,fill=fBlueBg,minimum width=2.50cm] (output) at (11.92,.87) {$o$: assemble output};
\draw[arr] (read.south)--(output.north);
\draw[arr] (other.south)--(15.76,.87)--(output.east);
\draw[evidence,dashed] (output.south)--(11.92,.23)--(17.23,.23)--(17.23,2.97)--(obs.east);
\node[small,text=fGold,fill=white,inner sep=1pt] at (14.62,.23) {evaluation feedback};
\node[small,align=left,anchor=west] at (7.92,.47) {Update: $p,c,o$\\Retain: $u$};
\end{tikzpicture}
\endgroup

%% file: figures/qwen_revision.tex
\begingroup
\definecolor{rBlue}{HTML}{426F9E}
\definecolor{rBlueBg}{HTML}{E7EFF7}
\definecolor{rGold}{HTML}{A56A19}
\definecolor{rGoldBg}{HTML}{FFF1D3}
\definecolor{rGray}{HTML}{F3F3F3}
\begin{tikzpicture}[x=1cm,y=1cm,>=Latex,
 font=\fontfamily{phv}\fontsize{8}{9.2}\selectfont,
 box/.style={draw=black!70,fill=white,line width=.6pt,inner sep=3pt,align=center,minimum height=.42cm},
 head/.style={font=\fontfamily{phv}\fontsize{9}{10}\selectfont\bfseries,anchor=west},
 note/.style={font=\fontfamily{phv}\fontsize{7.4}{8.5}\selectfont,align=center},
 feedback/.style={-{Latex[length=2.5pt,width=2.4pt]},draw=rGold,line width=.75pt}]
\node[head] at (.02,4.18) {(a) Six semantic levels};
\node[head] at (5.70,4.18) {(b) Four-edge feedback path};
\node[head] at (11.42,4.18) {(c) Local update and revalidation};

\foreach \y/\t in {3.55/{1. Attention semantics},3.02/{2. Prefill algorithm},1.96/{4. Packing / score storage},1.43/{5. QK--softmax--PV compute}}
 {\node[box,text width=4.65cm] at (2.49,\y) {\t};}
\node[box,fill=rBlueBg,text width=4.65cm] at (2.49,2.49) {3. Query tiling};
\node[box,fill=rGoldBg,draw=rGold,text width=4.65cm] at (2.49,.90) {6. CUDA hardware configuration};
\node[note] at (2.49,.23) {Hierarchy inside attention;\\the 24 model layers are a separate dimension.};

\node[box,fill=rBlueBg,text width=4.20cm] (tile) at (8.17,3.55) {Query tile $q:\ 128\rightarrow32$};
\node[box,text width=4.20cm] (geometry) at (8.17,2.91) {Geometry};
\node[box,text width=4.20cm] (storage) at (8.17,2.27) {Score storage};
\node[box,text width=4.20cm] (compute) at (8.17,1.63) {Compute};
\node[box,fill=rGoldBg,draw=rGold,text width=4.20cm] (hardware) at (8.17,.99) {Hardware configuration};
\draw[feedback] (hardware.north)--(compute.south);
\draw[feedback] (compute.north)--(storage.south);
\draw[feedback] (storage.north)--(geometry.south);
\draw[feedback] (geometry.north)--(tile.south);
\node[note,text=rGold] at (8.17,.23) {$q=64$ rejected: $262{,}144>232{,}448$ B;\\the commitment remained $q=128$.};

\node[box,fill=rBlueBg,text width=5.40cm,minimum height=1.10cm] at (14.24,3.32)
 {\textbf{Changed source (4)}\\Geometry, packing,\\score storage, compute};
\node[box,draw=rBlue,text width=5.40cm,minimum height=.82cm] at (14.24,2.18)
 {\textbf{Fingerprint update only (2)}\\Hardware configuration, output};
\node[box,fill=rGray,text width=5.40cm,minimum height=.82cm] at (14.24,1.13)
 {\textbf{Independent source retained (2)}\\RoPE/cache, decode};
\node[note] at (14.24,.22)
 {Accepted $q=32$: $131{,}072<232{,}448$ bytes\\Candidate rebuilt, full model validated};
\end{tikzpicture}
\endgroup